\documentclass[runningheads]{llncs}
\usepackage{todonotes}
\usepackage[T1]{fontenc}

\usepackage{graphicx}

\begin{document}
\begin{sloppypar}
\title{Organizing an Educational Space Hackathon \\ with an Analog Astronaut Crew}
\titlerunning{Organizing an Educational Space Hackathon with Analog Astronauts}
\author{Wieslaw Kopec\inst{1}\orcidID{0000-0001-9132-4171} \and
Maciej Grzeszczuk\inst{1}\orcidID{0000-0002-9840-3398}\and
Kinga Skorupska\inst{1}\orcidID{0000-0002-9005-0348}\and
Barbara Karpowicz\inst{1}\orcidID{0000-0002-7478-7374}\and
Pavlo Zinevych\inst{1}\orcidID{0009-0008-9250-8712} \and
Mateusz Szewczyk\inst{1}\orcidID{0000-0002-7251-9421} \and
Wiktor Stawski\inst{1}\orcidID{0000-0001-8950-195X} \and
Rafał Masłyk\inst{1}\orcidID{0000-0003-1180-2159}}
\authorrunning{W. Kopeć et al.}
\institute{Polish-Japanese Academy of Information Technology,
\email{wkopec@pja.edu.pl}}
\maketitle              % typeset the header of the contribution
\begin{abstract}
In this paper we present the case study of organizing a space-themed hackathon with experts, who shared their experiences as analog astronauts. We focused on the transdisciplinary nature of crews, looking for opportunities to select interested talents from among students who would not participate in a quick competition, but initiate projects that could translate into long-term development opportunities and a potential future career in the dynamically developing space sector. The results of the work define some basic problems faced by habitat crews and indicate the direction potential solutions could take. We also share recommendations on how to organize research-themed hackathons with experts.
\end{abstract}
\begin{figure}
  \includegraphics[width=\textwidth]{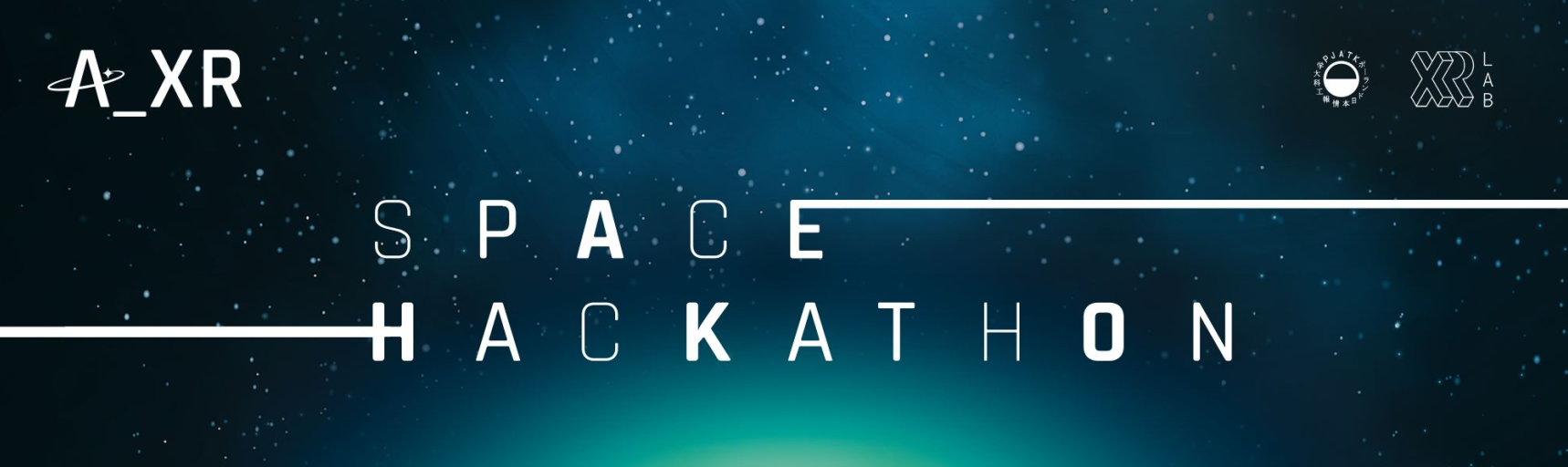}
  \caption{Space Hackaton logo, created as part of a consistent visual identity for the event.}
  \label{fig:teaser}
\end{figure}

\section{Rationale}

The successor to the Apollo program, the Artemis program, led by the Space Launch System and SpaceX Human Landing System, is growing inexorably and space agencies target 2030–2040 for a human landing on another planet. 
To this end, many private initiatives have established space habitats \cite{habitats} to study the psychological and psychophysiological effects of isolation and confinement in small spaces. Findings inform the design of future bases and interplanetary missions \cite{humanfactor,integration,delatorre2024analogs}. They also enable research on crew dynamics and problem-solving under such conditions \cite{grzeszczuk_et_al:OASIcs.SpaceCHI.2025.11}, as cooperation is vital for upcoming multi-person lunar and Mars missions of up to 4 passengers \cite{10.1007/978-3-032-05802-7_36}.
The MARS500 mission, which began on June 3, 2010 and last until November 5, 2011, took place in an enclosed habitat simulating a spacecraft, in which several analog astronauts lived for 520 days. Crew roles were periodically rotated to assess task performance \cite{mars500}. On the other side of the globe, NASA has what is known as Project NEEMO, which is a symbolic and practical preparation of future astronauts for missions to the Moon. NEEMO, or NASA Extreme Environment Mission Operations, is a base located below sea level so that crew members can feel the isolation and the danger that lurks outside the outpost's windows. Crew members there, called Aquanauts, live from 7 to 14 days underwater and perform tasks analogous to future lunar and Mars missions \cite{neemo}. These show the importance of exploring and co-creating solutions for space co-habitation. We believe various types of hackathons \cite{lo_2020}, are among the most promising tools for such exploration. The first event to use the term Hackathon is considered to be OpenBSD, which took place in the city of Calgary on June 4, 1999 \cite{roy_2015}. Since then there have been more than 1,000 Hackathons a year worldwide, of which about 48.5 \% are private sector initiatives \cite{siva_2021}. Such events increasingly involve experts to expand possibilities and ensure outcomes are both theoretically grounded and practically applicable. This paper presents results from a space-themed hackathon that included experts sharing their experiences as analog astronauts.

 \begin{figure}[h!]
 \centering
\includegraphics[width=1\textwidth]{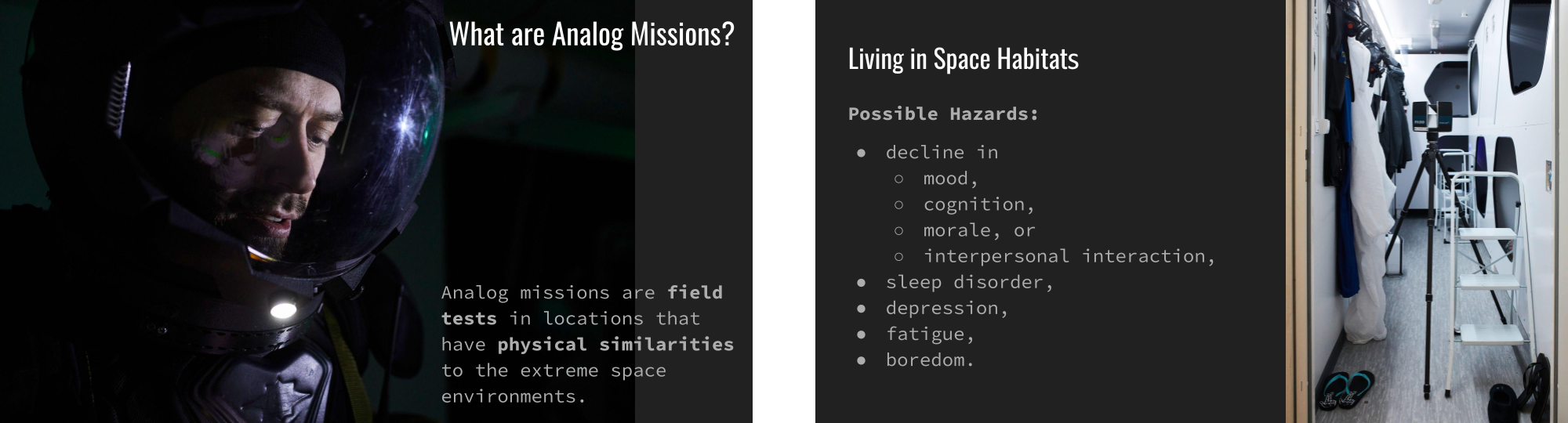}
 \caption{Slides introducing the hackathon theme, co-presented by the AlphaXR team during the empowerment session.}
 \label{fig:habitats}
\end{figure}

\section{Method: Organization of the Space Hackathon}

The Space Hackathon was organized between the 20th and 22nd of May 2022.
The event started on Friday, with an empowerment session and division into crews. This was followed by a brief kick-off on Saturday at noon, an intense period of 24-hour work, and the concluding presentations on Sunday. Hackathon recruitment was conducted in parallel with the information updates on Alpha XR crew mission. Students were encouraged to participate by e-mail and in person by XR Lab members during the Alpha XR events. The aim of the hackathon was to develop solutions for space habitats and crew members that would allow them to function optimally \cite{10.1007/978-3-031-37649-8_29}. It was inspired by an analog Lunar mission conducted by three members of our university and two outside participants, a photographer and an ESA employee\footnote{More information on the mission itself can be found here: https://alpha.xrlab.pl/}.

 \begin{figure}[h!]
 \centering
\includegraphics[width=1\textwidth]{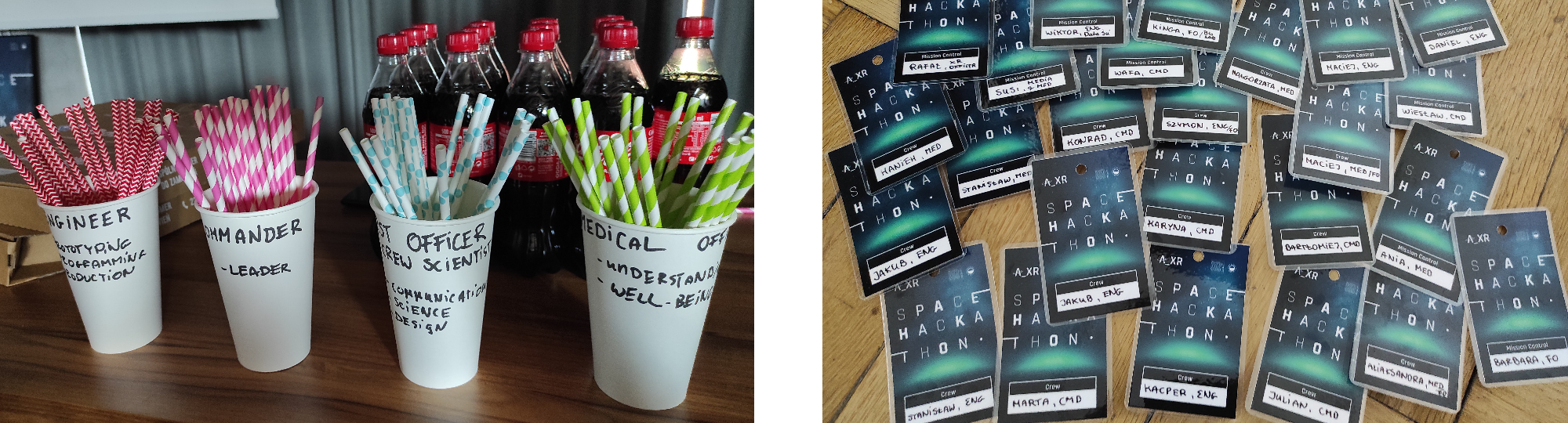}
 \caption{Students chose their roles during the Friday empowerment session and formed crews to complement each other's skills.}
 \label{fig:roles}
\end{figure}

As the analog habitat theme was far from the experience of participating students, the analog astronatus, who took part in the Alpha XR mission, explained the challenges of ICE (Isolated, Confined, Extreme) conditions. The analog astronaut crew also explained their roles within the habitat: Commander, Medical Officer, First Officer and Engineer. These roles were later mapped to the roles presented during a teamwork dynamics lecture given by our career office. Each participant had results of a career guidance questionnaire, which made them more aware of their strengths and weaknesses. Based on this information, the students chose posts for themselves by picking a coloured straw (as seen in Fig. \ref{fig:roles}). Finally, based on their choice of roles and their expertise, participants divided into teams of three in a matchmaking session. Each team consisted of two people from computer science majors and one from an art or information management department. 

\section{Results: Collaboration and Outputs}

\subsection{Crew 1 - 3 members}

 \begin{figure}[h!]
 \centering
 \includegraphics[width=0.77\textwidth]{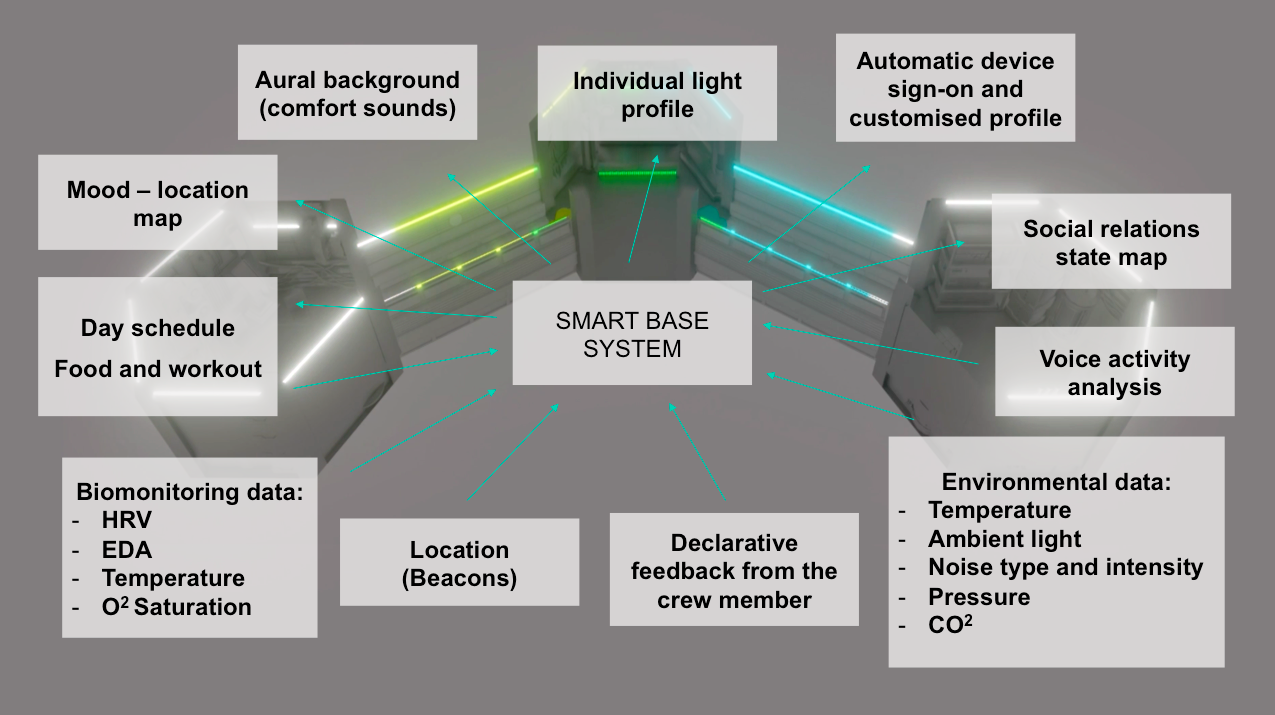}
 \caption{Diagram illustrating the components of the Smart Base System [Crew1].}
 \label{fig:sbs_storyboards}
 \vspace{-15pt}
\end{figure}

The crew debriefed all available participants of the Alpha XR crew for the insight on the most common nuisances during their 14-day mission. Armed with that knowledge, formed an idea of the Smart Base System, a Machine Learning driven engine that would gather inputs such as crew vitals, location, environmental data, daily schedules and mission objectives as well as declarative feedback coming from the members and use it to influence the areas of the crew interaction for their optimal comfort.

\begin{figure}[h!]
        \centering
        \vspace{-10pt}
        \begin{tabular}{cc}
	    \includegraphics[width=0.3\textwidth]{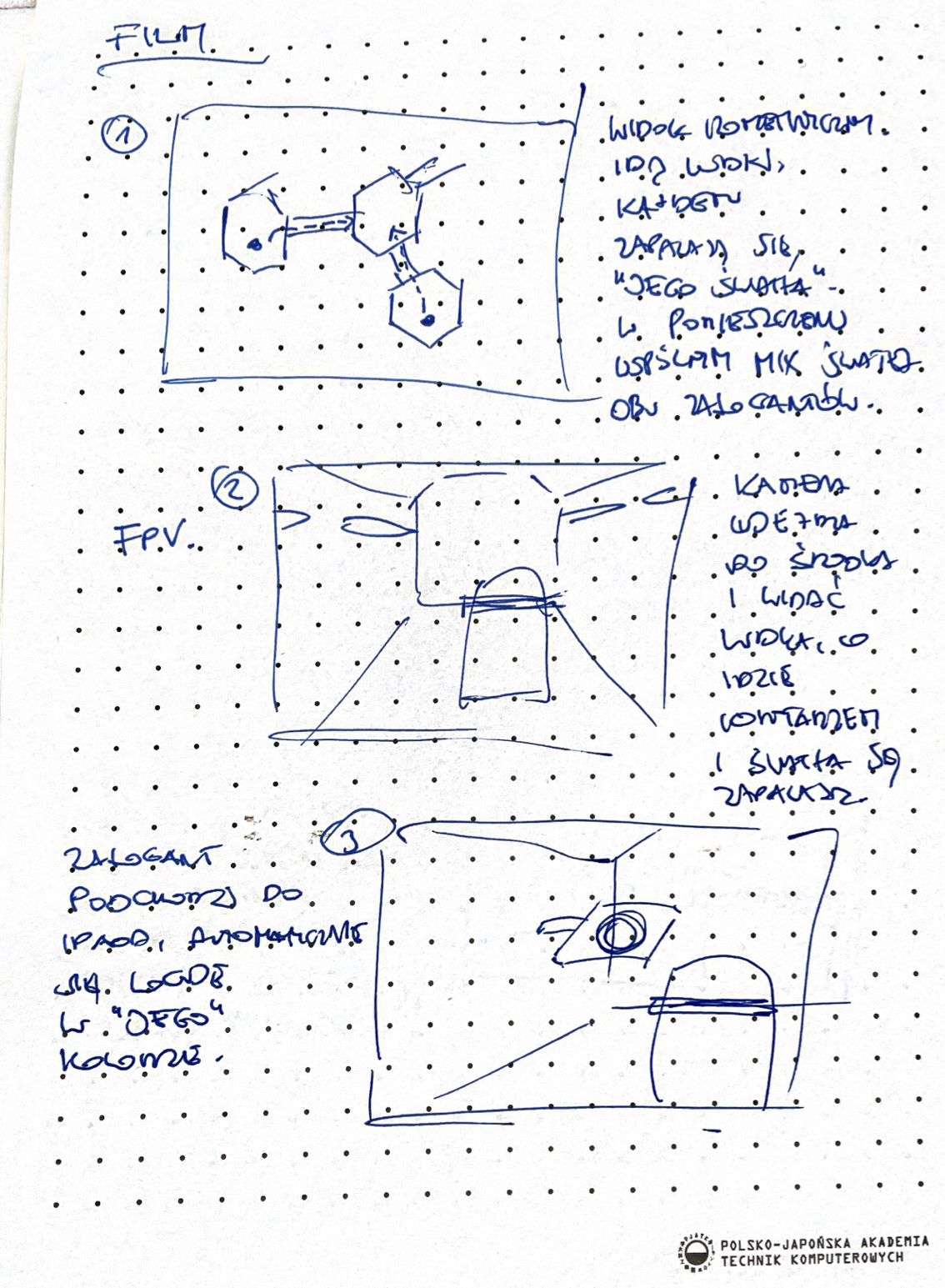}
	    \includegraphics[width=0.5\textwidth]{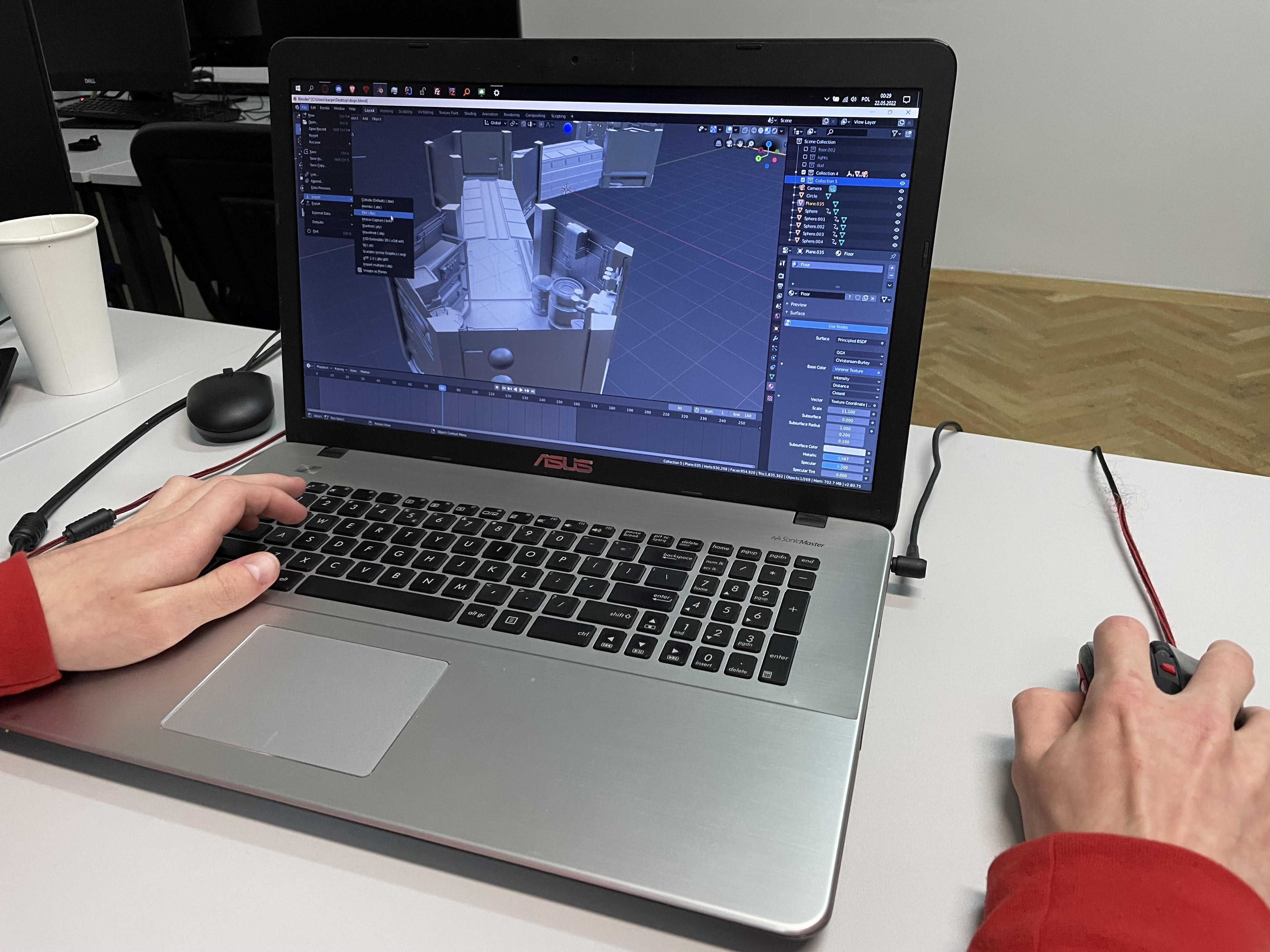}
        \end{tabular}
        \caption{Left: Storyboards for the video clip, Right: Habitat design [Crew1].}
        \label{fig:sbs_product}
        \vspace{-15pt}
\end{figure}

Three main areas of improvement were identified: environmental, technical, and social aspects of long-term habitation in Isolated, Confined, and Extreme (ICE) environments. Lighting, soundscape, and temperature would be automatically adjusted according to individual crew profiles. To streamline human–computer interaction, automatic sign-on and personalized workspaces would be available at each terminal. Crew responses would be continuously monitored through both self-reports and passive data, including physiological signals, movement patterns, location use, and sentiment analysis of voice communication. This continuous feedback loop would support adaptive systems that optimize living conditions, track social dynamics, adjust work schedules to reduce tension, and alert mission control to emerging needs for psychological support.

\subsection{Crew 2 - 3 members}

 \begin{figure}[h!]
 \centering
 \vspace{-15pt}
 \includegraphics[width=0.35\textwidth]{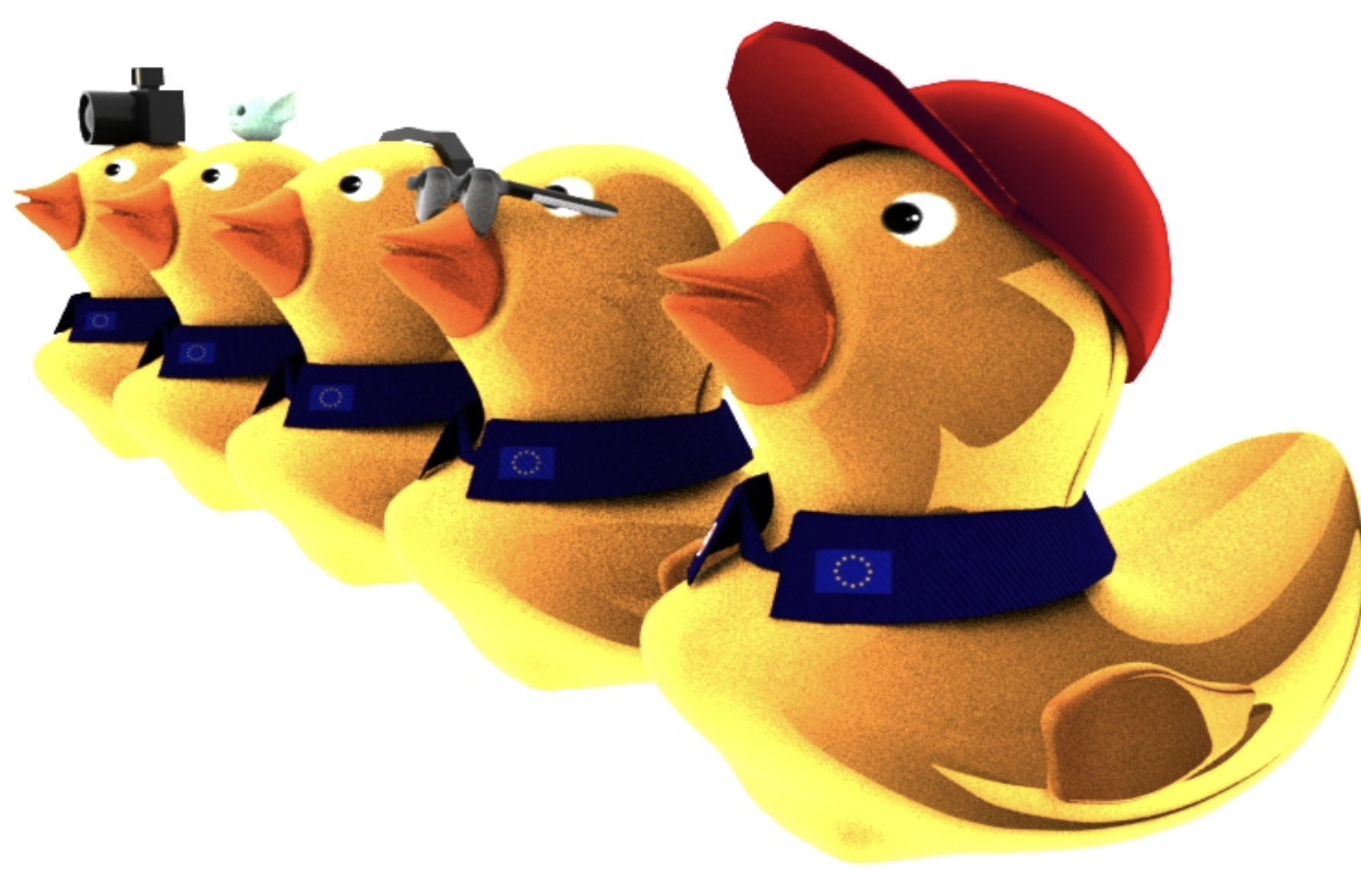}
 \caption{Customisation of the duck avatars for the personal assistant project [Crew2].}
 \vspace{-15pt}
 \label{fig:dak_duckies}
\end{figure}

The crew proposed a smart personal assistant designed to address isolation, communication, and day-planning challenges in space habitats. The assistant takes the form of a yellow ducky, introducing a playful, tactilely pleasant physical interface to counteract the procedural monotony of space routines. Communication occurs primarily through natural language, personalized for each crew member, and fully integrated with the station’s central computer to access messages, calendar events, crew locations, and other key data in real time. The ducky attaches to the user’s shoulder via a quick-latching mechanism and can also interface with a companion tablet application that offers a visual communication mode with an interactive base map and chat interface. Session deliverables included a 3D-printed prototype, a functional latching connector, and the application framework.

\subsection{Crew 3 - 3 members}

The concept addressed loneliness and the sense of separation from friends and family during long-term space missions, particularly when real-time communication with Earth is impossible. The proposed solution involved interactive AI-driven holograms, based on scans and behavioral data of the crew member’s close relatives, to enable offline, naturalistic interaction. The project proceeded through four phases: recording family behavior, training an AI model to mimic it, integrating the model with a 3D holographic representation (“SpaceFam”), and extending its use as an educational or training tutor.

\begin{figure}[h]
        \centering
        \begin{tabular}{cc}
	    \includegraphics[width=0.45\textwidth]{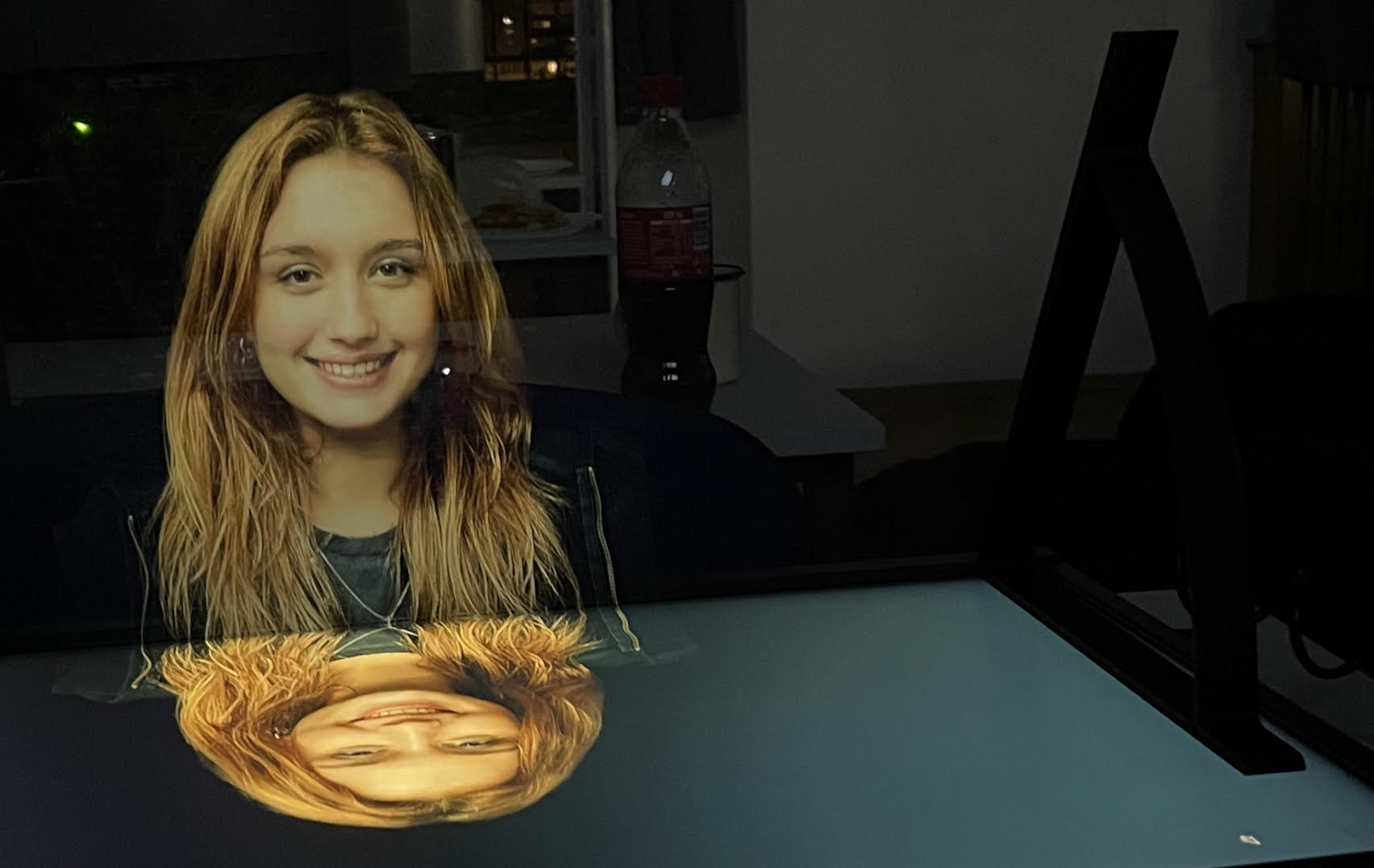}
	    \includegraphics[width=0.45\textwidth]{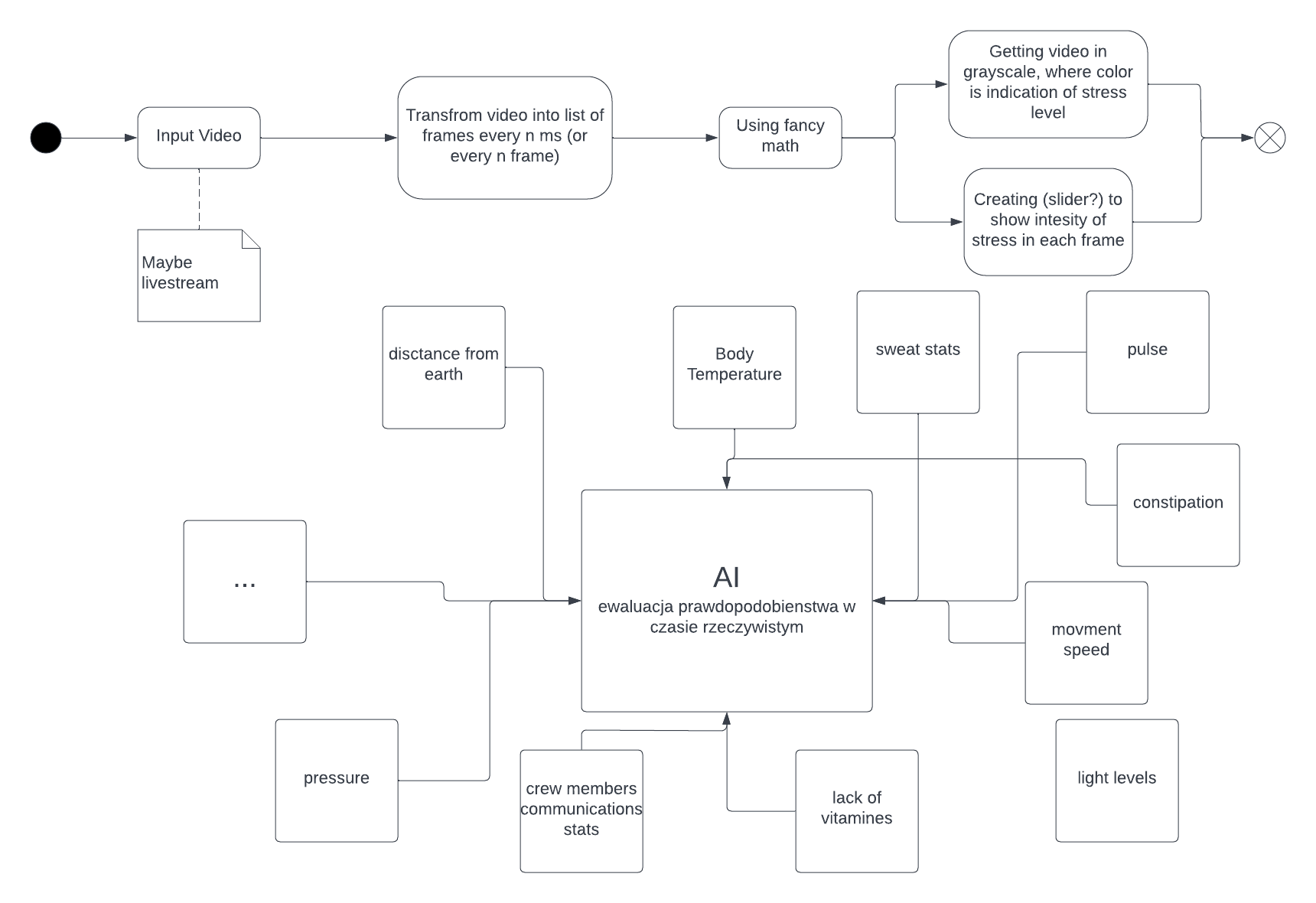}
        \end{tabular}
        \caption{Left: Live working demo of the SpaceFAM project [Crew3], Right: High level design of the mood and stress sensor [Crew4].}
        \label{fig:sbs_product}
        \vspace{-10pt}
\end{figure}

The crew developed a proof of concept by prototyping an interactive conversational mock-up using open-source modules and 3D-printing a semi-reflective display structure. Both efforts succeeded, resulting in a visually striking demonstration. Post-presentation discussion raised ethical concerns about replicating real individuals as chatbots, but also reinforced the concept’s potential for asynchronous emotional communication - tokenizing and transmitting meaningful exchanges for later replay through the holographic interface.

\subsection{Crew 4 - 3 members}

The crew proposed a sensor system for spacecraft cockpits that would analyze video feeds to detect and color-code crew stress levels using a perceptron-based model trained on pre-recorded footage. A second phase envisioned adaptive interventions, such as adjusting lighting and ambient Earth sounds to mitigate stress during long missions. During the hackathon, efforts focused on developing a proof-of-concept mood detection model, whose preliminary results and high-level design were presented at the closing event.

\subsection{Crew 5 - 2 members (1 quit midway and was replaced)}

\begin{figure}[h]
        \centering
        \vspace{-15pt}
        \begin{tabular}{cc}
	    \includegraphics[width=0.47\textwidth]{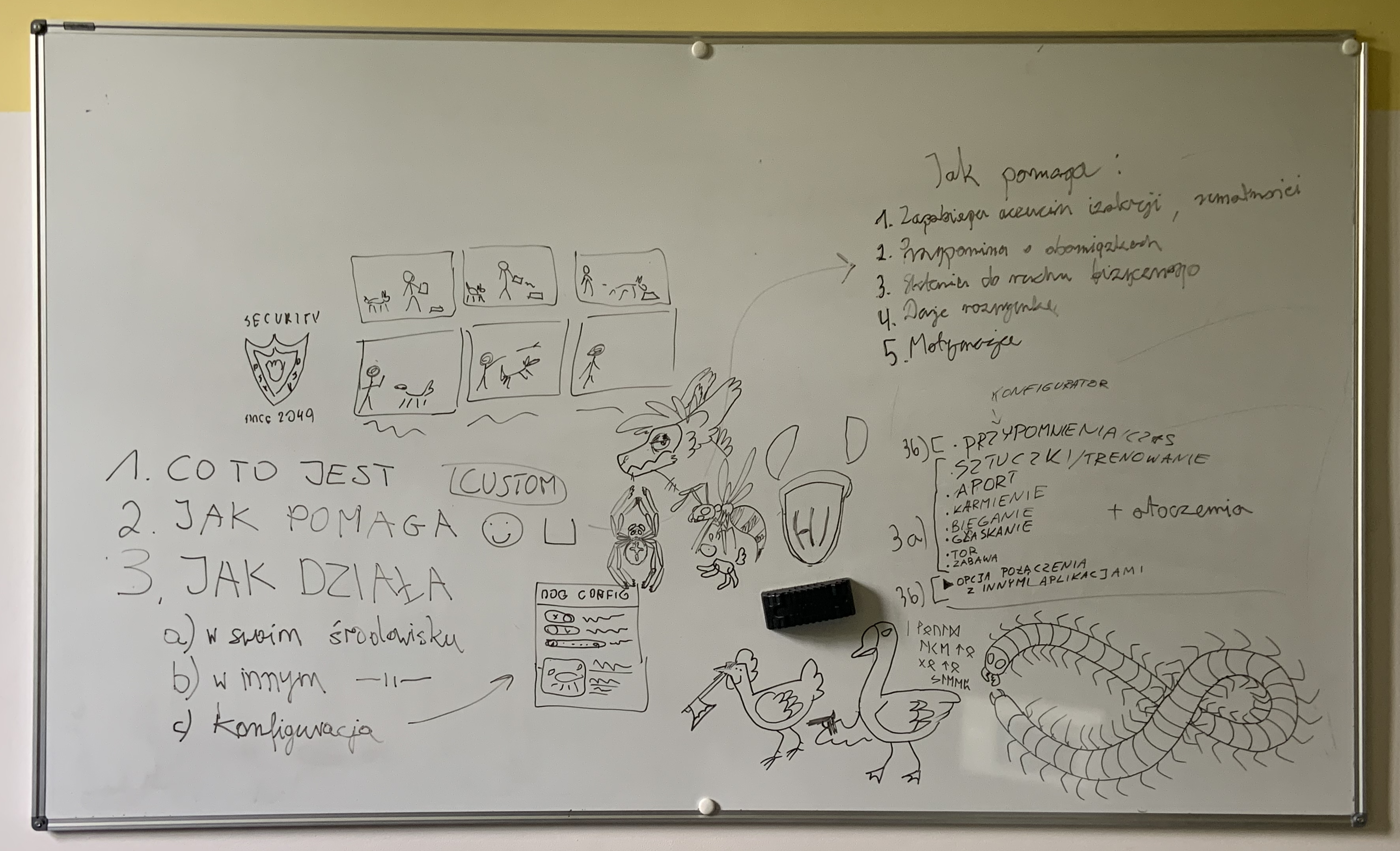}
	    \includegraphics[width=0.51\textwidth]{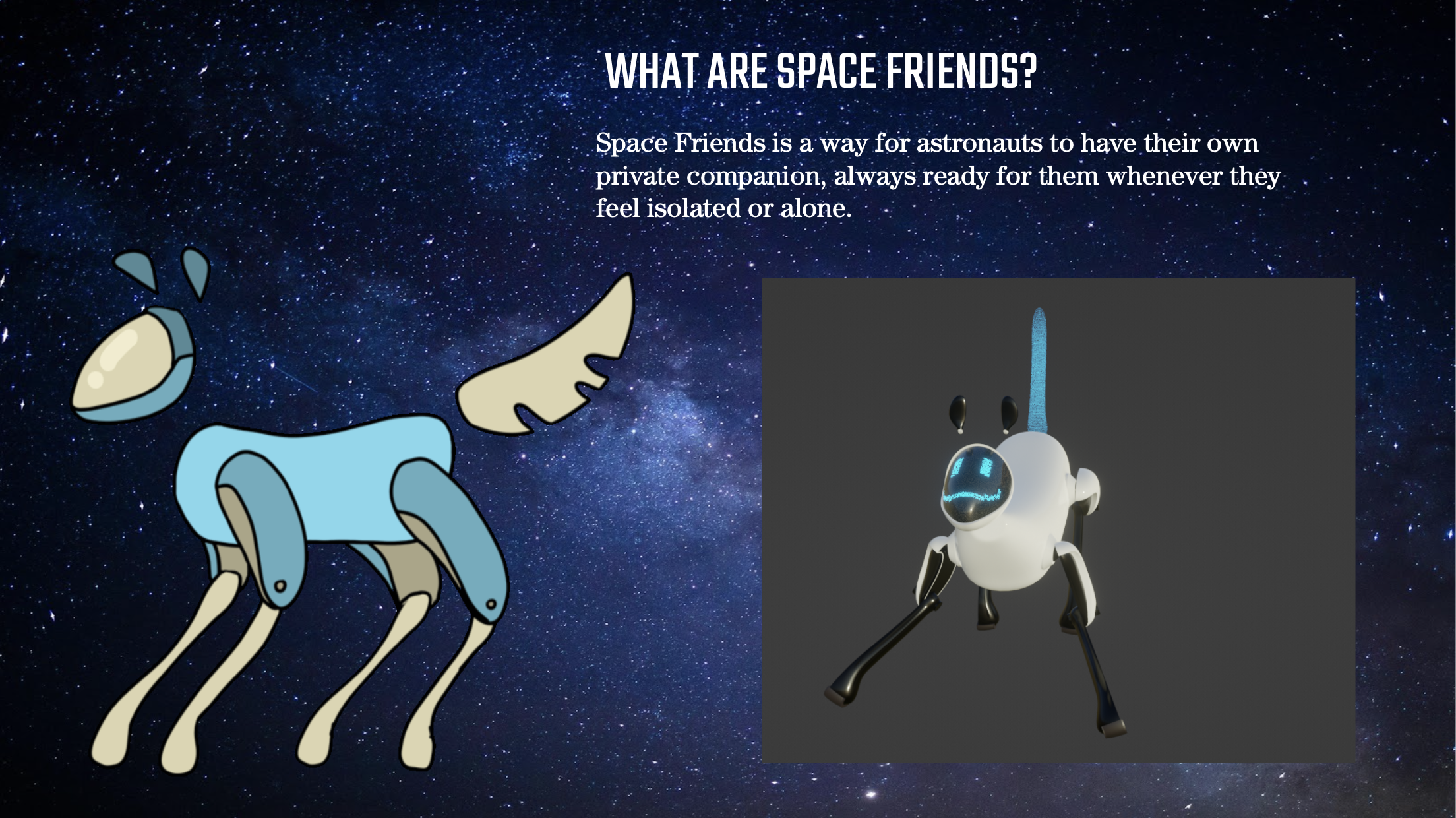}
        \end{tabular}
        \caption{Left: Brainstorm on the CyberDOG [Crew5], Right: End presentation for the Space Friend - a dog with a face that can show emotions [Crew5].}
        \label{fig:sbs_product}
        \vspace{-12pt}
\end{figure}

The project addressed astronaut mental well-being by developing Space Friend. It was a simulated dog companion that accompanies crew members through daily routines. The AI-driven pet adapts to the user’s mood, behavior, and preferences, evolving physically and emotionally over time. Through VR and extended reality, Space Friend integrates into the user’s environment, offering interaction, motivation for exercise, reminders, and emotional support. Its facial display conveys expressions and key information, such as a daily planner, while versions can run on handheld or desktop devices. In discussion, the concept was also proposed for elderly users experiencing isolation or limited mobility.

\section{Discussion: Lessons Learned}

\subsection{Pre-flight}

\subsubsection{Crew Formation}

Future pre-flight briefings should include guidance on crew formation priorities. We observed that participants who arrived as preexisting pairs tended to form groups together, adding a third member to meet the target crew size rather than forming new combinations. Such pair-based crews often shared overlapping skills, interests, and perspectives, which inadvertently reduced diversity and problem-solving potential. In small crews of three, variation in academic background, experience, and environment can substantially enhance task performance. Moreover, teams composed entirely of individuals unfamiliar with one another are less likely to rely on insider language or exclude others from decision-making.

\subsubsection{Personal Data and Ethics}

The controversy about the ethical side of registering a family of astronauts in their daily activities to recreate them as ship bots shows that an important element of the pre-flight briefing should be briefly acquainting students with ethics in the context of human rights to privacy, data processing, and new technologies related to it. This is especially crucial if hackathon outputs ought to relate to human factors studies, and it is unclear whether all hackathon participants have the necessary background, which makes them sensitive to the issues of privacy and ethics.

\subsection{Flight}

\subsubsection{Event scaling}

We prefer events of a scale adequate to the capacity of the event staff to handle. For this hackathon, the ratio of organizers to contestants was 1:2. This value may seem high at first, but it should be considered that the event lasts 24/7 and must be professionally served also in the late night or early morning hours, therefore some staff rotation is necessary. Resulting close contact with participants allows to defuse potential disagreements coming from mismatches within the crew, suggest an adjustment of the project scale to match the available timeframe or to verify certain assumptions with specialist in the respective area. Hence, the time of the crew members participating in the event can be better used and their energy invested in solving core problems to the satisfaction of all interested parties.

\subsubsection{Formative Evaluation of Outputs and Experts' Involvement}

During the hackathon, our analog astronaut crew was available to consult, and they were making rounds at midnight and in the morning to touch down with all of the crews. 
Yet, this was not enough, to ensure that this expert knowledge was used/sought after by some of the crews. Clearly presenting alignment with the needs of the target group as a key criterion during project evaluation may have encouraged crews to consult the experts more. Additionally, presenting key concepts behind participatory design and sharing experiences from failed projects that did not research user needs sufficiently may have been an additional incentive to benefit from end-user expertise.

\subsection{Post-flight}

\subsubsection{Expectation Management}

The design assumptions of our event were that the jury will distinguish the crews, pointing to the strengths of their work, being aware that the design concepts developed in such a short time by transdisciplinary crews may be difficult to compare with each other on a linear scale. The lesson learned from this event is that the connotations of the word "hackathon" with competition are very strong, and some participants were surprised by the fact that no universal winners were indicated.

\subsubsection{Data Management}

Hackathons provide diverse data, including teamwork products, survey results, judges' notes, session recordings, etc. So, proper procedures and tools to identify, log, and store data are necessary. Evaluation of the results or derivative work on the information collected may be performed with a significant time offset, and if care is not taken, some of the files may not be available, or the information may need to be reconstructed from the bits and pieces held by individuals. We recommend preparing a checklist of all the sources and the expected products, and appointing one person responsible for securing all the deliverables. Local copies need to be kept, especially when the products come in a form of a link to an external repository, which might work perfectly well during the hackathon but may be deleted shortly after.

\section{Conclusions}
Our Space Hackathon crews created very diverse projects, which not only reflected on the needs of astronauts in ICE conditions, but could also claim terrestrial applicability in other scenarios. Solutions though of for habitats could fit many co-habitation contexts, while a friendly physical or cross-application VR assistant may increase the mental well-being of those swamped with both real and virtual tasks. We hope these projects illustrate how designing for users in extreme conditions can, much like the curb-cut effect, inspire socially sensitive solutions that enhance well-being for all. The results demonstrate the value of transdisciplinary teams in project planning beyond everyday technological applications and show that effective early-stage information use leads to more focused outcomes. The ethical and organizational challenges encountered highlight the organizers’ responsibility to ensure clear, well-structured briefings that enable participants to make full use of the available time, resources, and expertise. This study extends our earlier recommendations on organizing thematic hackathons \cite{goethe,onlinehack} and touches upon the domain of co-designing for users with unique needs and experiences.

\bibliographystyle{splncs04}
\bibliography{bibliography}

\end{sloppypar}
\end{document}